\documentclass[longauth]{aa}
\usepackage{float}
\AtBeginDocument{\nolinenumbers\let\linenumbers\relax}
\usepackage{graphicx}
\usepackage{amsmath}
\usepackage{txfonts}
\usepackage{xcolor}
\usepackage{booktabs}
\usepackage{threeparttable}
\usepackage{longtable}
\usepackage{array}
\usepackage[colorlinks,allcolors=blue]{hyperref}

\renewcommand{\deg}{\ensuremath{{}^\circ}}

\makeatletter
\let\aog@Hy@Warning\Hy@Warning
\def\Hy@Warning#1{\def\aog@temp{#1}\def\aog@emptyanchor{Ignoring empty anchor}\ifx\aog@temp\aog@emptyanchor
  \else
    \aog@Hy@Warning{#1}\fi
}
\makeatother

\begin{document}

\title{Nearly coplanar orbits of giant planets with periods between one month and a century, from Gaia DR4 and Hipparcos}

\author{K.~K.~Kalinowski\inst{1}
	\and S.~H.~Albrecht\inst{1}}

\titlerunning{Nearly coplanar orbits of giant planets with periods between one month and a century}
\authorrunning{Kalinowski and Albrecht}

\institute{Department of Physics and Astronomy, Aarhus University, Ny Munkegade
	120, DK-8000 Aarhus C, Denmark\\
	\email{kamil@phys.au.dk, albrecht@phys.au.dk}}

\date{Received ; accepted }

\abstract{ Mutual inclination—the angle between the orbital planes of planets—is
	a key diagnostic of the architecture and dynamical history of multi-planet
	systems, but remained so far largely unknown for systems hosting multiple
	long-period giant planets. Transits and radial velocities are not well
	suited to measure mutual inclinations. \emph{Gaia} Data Release 4 (DR4)
	provided epoch astrometry across the entire sky, enabling three-dimensional
	orbit characterization. Many of the brightest and nearest known multi-outer
	giant planet systems have already been extensively monitored with radial
	velocities, making them prime targets for joint Gaia+RV orbit investigation.
	Adding \emph{Hipparcos} astrometry additionally allows to constrain the alignment
	between planets well sampled by Gaia and those on longer orbits. We identify
	39 known systems with at least two giant planets and large predicted
	astrometric signals and jointly fit Gaia DR4 epoch astrometry and archival
	RVs, adding Hipparcos intermediate astrometry for 23
	systems. Our sample favors a population concentrated at low mutual
	inclinations. We constrained their population-scale mutual-inclination
	Fisher width to 9.6 degrees. The predominance of low mutual inclinations
	consistent with formation in a common disk and retention or subsequent
	recovery of alignment.

}


\maketitle

\section{Introduction}

Mutual inclination, the angle between the orbital planes of planets in a system,
is a potentially insightful diagnostic of planetary-system formation and
dynamical evolution.

The planets of the Solar System move in nearly the same plane. Their mutual
inclinations have a root mean square below $2^\circ$, and the orbits of Jupiter
and Saturn are inclined by $1.26^\circ$ to each other \citep{Simon+1994}. The
Sun's equator is inclined by $6^\circ$ to the invariable plane of the planetary
orbits \citep{BeckGiles2005,SouamiSouchay2012}. The near alignment of the
planetary orbits with each other and with the solar equator was early evidence for
the solar nebular theory, in which the Sun and its planets formed from one
rotating, flattened cloud. That theory has since been superseded, but current
theories of star and planet formation still expect a young star and the planets
that form around it to have nearly aligned angular momenta.

Low mutual inclinations suggest a quiescent dynamical history. Giant planets
form within protoplanetary disks, either through core accretion
\citep{Pollack+1996,HubickyjBodenheimerLissauer2005} or gravitational
instability \citep{Boss1997}. Planets that form in the same disk are therefore
expected to start on nearly coplanar orbits. Subsequent damping by gas disks
\citep{BitschKley2011} and dynamical friction from planetesimal populations
\citep{KokuboIda1995,GoldreichLithwickSari2004} can further drive systems toward
low eccentricities and low mutual inclinations.

In contrast, significant mutual inclinations are indicative of more turbulent
pasts, potentially shaped by dynamical instabilities such as planet-planet
scattering
\citep{HuangPetrovichDeibert2017,MustillDaviesJohansen2017,PuLai2021}, secular
chaos, or high-eccentricity migration driven by distant companions
\citep{WuMurray2003,FabryckyTremaine2007,DawsonJohnson2018}. For example
\citet{Chatterjee+2008} predicts planet--planet scattering broadens the
distribution of relative inclinations between surviving giant planets, and
report that $\sim20\%$ of final stable two-giant systems have mutual
inclinations of more than $40^\circ$. Convergent disk-driven migration into the
2:1 resonance might pump the mutual inclination of two giant planets to
$\sim30^\circ$, and during later coupled eccentricity--inclination oscillations
to $\sim60^\circ$ \citep{ThommesLissauer2003}, and chaotic as well as resonant
secular interactions may also excite inclinations
\citep{WuLithwick2011,Hamers+2017,PetrovichDeibertWu2019,GratiaFabrycky2017,RodetLai2021}.

Mutual inclinations have been measured in particular classes of systems. The
compact multi-planet systems found by the \emph{Kepler} and TESS transit
missions, composed primarily of planets between Earth and Neptune, generally
have low mutual inclinations, estimated to be $\lesssim5^\circ$
\citep[e.g.,][]{TremaineDong2012,Fabrycky+2014,Xie+2016,HermanZhuWu2019}. For a
few pairs of giant planets, dynamical modeling of transit timing and duration
variations gave mutual inclinations of $0.43^{+0.40}_{-0.26}\,\mathrm{deg}$ for
Kepler-46 \citep{Nesvorny+2012,SaadOlivera+2017} and $9^{+8}_{-6}\,\mathrm{deg}$
for Kepler-419, near-coplanar despite the large eccentricity of its inner giant
\citep{Dawson+2014}. For Kepler-108 $24.2^{+10.8}_{-7.8}$~deg were found by
\citet{MillsFabrycky2017}.

Mutual inclinations between planets at separations of several au have so far
been largely out of reach. Transit probabilities are proportional to the
inverse of the semi-major axis, and long periods restrict dynamical studies
based on transit timing and duration variations. Radial velocities (RVs)
measure the product of the planet mass and the sine of the orbital
inclination, but neither independently. Only in the rare systems where the
gravitational interaction between the planets can be sensed through RVs can
mutual inclinations be determined, as was the case in the flat GJ\,876 system
\citep{BeanSeifahrt2009}.

\begin{figure*}
	\centering
	\includegraphics[height=0.32\textwidth]{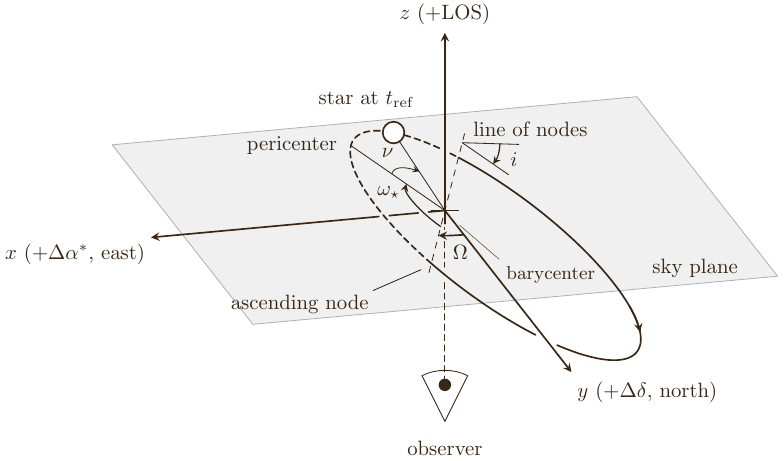}\hspace{0.05\textwidth}
	\includegraphics[height=0.25\textwidth]{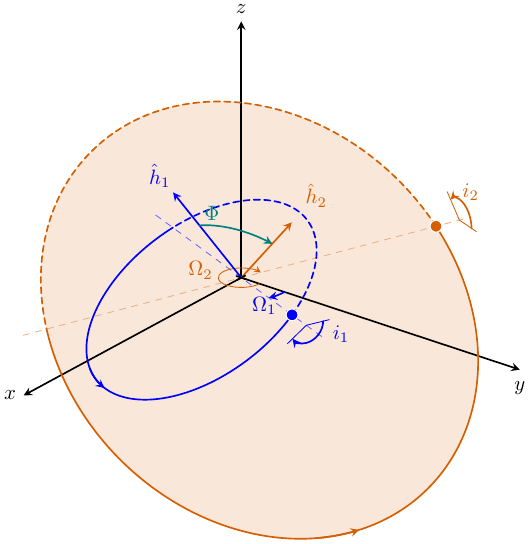}
	\caption{\textbf{Coordinate convention, orbital elements, and the mutual
			inclination.} Left panel: the sky plane (gray) is spanned by $x$ (east,
		$+\Delta\alpha^{\ast}$) and $y$ (north, $+\Delta\delta$); $z$ points
		along the line of sight away from the observer. The orbit shows the
		motion of a star around the barycenter (cross), drawn solid where it
		lies in front of the sky plane ($z<0$) and dashed behind it ($z>0$).
		The star crosses the sky plane at the ascending node moving away from
		the observer. Marked are the longitude of the ascending node $\Omega$,
		measured from north toward east, the argument of pericenter of the
		star $\omega_\star$, measured from the ascending node to the pericenter
		along the motion, the true anomaly $\nu$ at the reference epoch
		$t_{\rm ref}$, and the inclination $i$ between the orbital and sky
		planes. Right panel: two orbits around the common barycenter, with
		unit orbital angular-momentum vectors $\hat{h}_1$ and $\hat{h}_2$
		(equation~\ref{eq:hvec}), longitudes of the ascending node $\Omega_1$
		and $\Omega_2$, and inclinations $i_1$ and $i_2$. The mutual
		inclination $\Phi$ is the angle between $\hat{h}_1$ and $\hat{h}_2$
		(equation~\ref{eqmutincl}).}
	\label{fig:coordinate_convention}
\end{figure*}

Astrometry measures the orbital reflex motion of the host star projected on the
sky plane. It constrains all orbital parameters of the unseen companions, and
allows for determinations of mutual inclinations in systems hosting
giant planets on multi-year orbits. Planets c and d of \(\upsilon\)~And were the
first pair of exoplanets with a directly measured mutual inclination,
$29.9\pm1.0^\circ$, obtained from HST/FGS astrometry and RVs
\citep{McArthur+2010,Barnes+2011}.

ESA's all-sky astrometric mission \emph{Gaia} \citep{GaiaCollaboration+2016}
collected data for 10.5 years, from 25 July 2014 to 15 January 2025. Up to and
including its third data release (DR3), Gaia published one averaged position and
proper motion for most sources, but not the individual measurements. Combined
with the \emph{Hipparcos} positions, taken about 25 years earlier, the Gaia
positions give the motion of a star between the two missions. Together with RVs,
this motion gave mutual inclinations in a number of systems
\citep[e.g.,][]{BardalezGagliuffi+2021,BardalezGagliuffi+2025,XiaoFeng2025}.

The fourth data release \citep[DR4;][]{GaiaCollaboration+2026} was released on 2
December 2026. It is based on the first 66 months of observations, from 25 July
2014 to 20 January 2020, almost twice the 34 months of DR3. For the first time
it includes the astrometric measurement of each epoch, about 70 per source. The
measurement uncertainty per epoch is only a few tens of~$\mu$arcsec for stars
with Gaia G-band magnitude \(6\lesssim G\lesssim13\) \citep{Sahlmann+2026}.

Here we measure the mutual inclinations of giant-planet pairs in 16 known
multi-giant-planet systems by fitting Gaia DR4 epoch astrometry jointly with
archival RVs, and in 23 further systems by adding Hipparcos astrometry.

Sections~\ref{sec:Orbit Model} and~\ref{sec:analytic} present the orbital model
and the analytic expectation for the precision of a mutual inclination, and
Section~\ref{sec:Sample} describes the sample and the data, and
Section~\ref{sec:Orbit fits} the joint fits. We analyze the results with a population
model in Section~\ref{sec:results}.

\section{Orbital model}
\label{sec:Orbit Model}

Each planet $j$ induces a Keplerian reflex orbit of its host star around the
system barycenter,
\begin{equation}
	\label{eq:ellipse}
	r_j(\nu_j)=\frac{a_{\star,j}\,\left(1-e_j^{2}\right)}{1+e_j\cos\nu_j},
\end{equation}
with $r_j$ the distance of the star from the barycenter, $a_{\star,j}$ the
semimajor axis of the star's orbit, $e_j$ the eccentricity, and $\nu_j$ the true
anomaly, the angle from the pericenter to the star measured in the direction of
motion. The phase at time $t$ is set by the mean anomaly,
$M_j(t)=M_{0,j}+2\pi\,(t-t_{\rm ref})/P_j$, with $P_j$ the orbital period.
The mean anomaly connects to the true anomaly through the eccentric anomaly
$E_j$, defined by Kepler's equation,
\begin{equation}
	\label{eq:kepler}
	M_j=E_j-e_j\sin E_j,
	\qquad
	\tan\frac{\nu_j}{2}=\sqrt{\frac{1+e_j}{1-e_j}}\,\tan\frac{E_j}{2}.
\end{equation}
In units of the semimajor axis, the coordinates of the star within its
orbital plane, along the pericenter direction and the perpendicular in-plane
direction, are
\[
	X_j=\cos E_j-e_j,
	\qquad
	Y_j=\sqrt{1-e_j^{2}}\,\sin E_j.
\]
The size of the reflex orbit follows from the mass ratio: star and planet
orbit the common barycenter, so that
\begin{equation}
	\label{eq:massratio}
	a_{\star,j}=\frac{m_j}{M_\star+m_j}\,a_j,
	\qquad
	a_j^{3}=\frac{G\left(M_\star+m_j\right)P_j^{2}}{4\pi^{2}},
\end{equation}
where $m_j$ is the companion mass, $M_\star$ is the stellar mass, and $a_j$ the
semimajor axis of the relative orbit. If the planets do not interact, the reflex
motion of the star is the sum of independent Keplerian orbits, one per planet.

We use a right-handed Cartesian coordinate system $(x,y,z)$ attached to the
barycenter, illustrated in the left panel of
Figure~\ref{fig:coordinate_convention}. The $x$ and $y$ axes span the plane
tangent to the sky and point east and north, respectively; the $z$ axis points
along the line of sight (LOS), away from the observer. Positions in the sky
plane are the angular offsets $(x,y)=(\Delta\alpha^\ast,\,\Delta\delta)$ from a
reference position, with $\Delta\alpha^\ast\equiv\Delta\alpha\cos\delta$. The
coordinate $z$ and the radial velocity (see below) are positive for motion away
from the observer.

All orbital elements refer to the orbit of the star around the system
barycenter, as induced by a particular planet. The longitude of the ascending
node, $\Omega$, is measured in the sky plane from north ($+y$) toward east
($+x$); the ascending node is the node at which the star crosses the sky plane
($z=0$) moving away from the observer. The argument of pericenter of the star,
$\omega$, is measured in the orbital plane from the ascending node to the
stellar pericenter, in the direction of the star's motion; the pericenter of the
planet lies $180^\circ$ away.

The orbital inclination $i$ ranges from $0^\circ$, a face-on orbit whose angular
momentum vector points toward the observer and which appears on the sky
counterclockwise, from north through east, through $90^\circ$ (edge-on) to
$180^\circ$ (face-on, angular momentum pointing away from the observer).

The mutual inclination $\Phi$ is the angle between the orbital planes of two
planets, or equivalently the angle between the normals of these planes, the
directions of the orbital angular momenta. An orbit with inclination $i$ and
longitude of the ascending node $\Omega$ has the unit orbital angular-momentum
vector
\begin{equation}
	\label{eq:hvec}
	\hat{h}=\begin{pmatrix} \sin i\,\cos\Omega\\ -\sin i\,\sin\Omega\\ -\cos i \end{pmatrix}.
\end{equation}
For a face-on orbit ($i=0$) it points toward the observer, $\hat{h}=-\hat{z}$.
For orbits 1 and 2 the scalar product gives
\begin{equation}
	\label{eqmutincl}
	\cos\Phi=\hat{h}_1\cdot\hat{h}_2=\cos i_1\cos i_2+\sin i_1\sin i_2\cos(\Omega_1-\Omega_2).
\end{equation}
The right panel of Figure~\ref{fig:coordinate_convention} illustrates the
geometry. This is the standard expression for the mutual inclination of two
orbits that share a reference plane \citep[e.g.][]{Fekel1981}.

Astrometry alone does not determine which node of an orbit is ascending: the
orbit reflected in the sky plane gives the same sky positions at every epoch,
with $\Omega$ and $\omega$ both shifted by $180^\circ$ and $i$ unchanged.
Reflecting one orbit of a pair flips the sign of the second term of
equation~\eqref{eqmutincl}, so astrometry alone allows two solutions for the
mutual inclination. Radial velocities measure the motion along the line of sight
and select one of them.

\begin{figure}
	\centering
	\includegraphics[width=0.8\columnwidth]{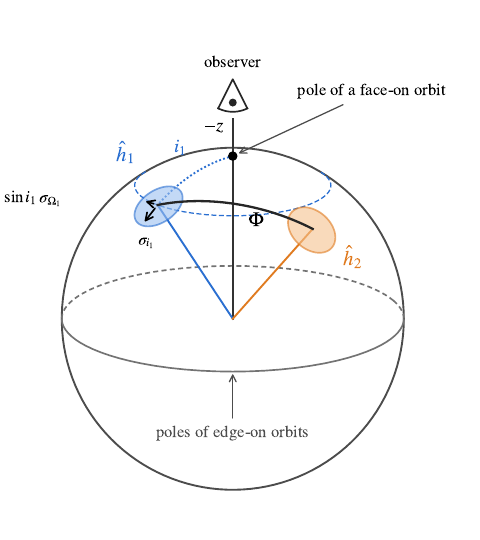}
	\caption{The geometry behind equation~\eqref{eq:sigphi_closed}. The
		pole of an orbit is the point where its orbital angular-momentum unit
		vector $\hat{h}$ of equation~\eqref{eq:hvec} pierces the unit sphere;
		the vertical axis points toward the observer, so the pole of a face-on
		orbit sits on top, at the marked point. The mutual inclination $\Phi$
		is the great-circle distance between the two poles, here drawn for
		$i_1=35^\circ$, $i_2=44^\circ$, and $\Phi=55^\circ$. An uncertainty
		in the inclination
		moves a pole along its meridian by $\sigma_{i}$; an uncertainty in the
		node moves it along its circle of constant inclination (radius
		$\sin i$), by $\sin i\,\sigma_{\Omega}$. For the Thiele--Innes fits
		the two displacements are equally large, equation~\eqref{eq:sigma_iOm},
		so each pole carries an isotropic uncertainty disc, and
		$\sigma_{\Phi}$ is the quadrature sum of the two disc radii. The node
		difference does not appear in the result.}
	\label{fig:pole_sphere}
\end{figure}

We model the star's motion on the sky as the sum of the standard single-star
terms and the Keplerian reflex motion induced by its planets. Writing the sky
position as the offset vector
$\mathbf{s}(t)=\left(\Delta\alpha^{\ast},\,\Delta\delta\right)^{\mathsf T}$,
\begin{equation}
	\label{eq:astro}
	\mathbf{s}(t)=\mathbf{s}_{0}+\boldsymbol{\mu}\,(t-t_{\rm ref})+\varpi\,\mathbf{p}(t)+\sum_j \mathbf{s}^{\rm orb}_{j}(t).
\end{equation}
The constant offset
$\mathbf{s}_{0}=(\Delta\alpha^{\ast}_{0},\,\Delta\delta_{0})^{\mathsf T}$ is the
position offset at $t_{\rm ref}$,
$\boldsymbol{\mu}=(\mu_{\alpha\ast},\,\mu_{\delta})^{\mathsf T}$ is the proper
motion, $\varpi$ is the parallax, and $\mathbf{p}(t)$ contains the parallax
factors. Each planet $j$ adds the reflex orbit $\mathbf{s}^{\rm orb}_{j}$ and
scaled to an angle by the parallax. On the sky it spans the angle
\begin{equation}
	\label{eq:scaledAmp}
	\alpha_j=\varpi\,a_{\star,j}/\mathrm{au}  .
\end{equation}

The same elements set the radial velocity of the star summed over all planets,
\begin{equation}
	\label{eq:rv}
	v(t)=\sum_j K_j\left[\cos\left(\nu_j(t)+\omega_j\right)+e_j\cos\omega_j\right],
\end{equation}
with the semi-amplitude
\begin{equation}
	\label{eq:K}
	K_j=\frac{2\pi\,a_{\star,j}\sin i_j}{P_j\sqrt{1-e_j^{2}}}.
\end{equation}
The measured radial velocities carry two additional terms in our model. For a
measurement obtained with spectrograph $k$,
\begin{equation}
	\label{eq:rvobs}
	v_k(t)=v(t)+\gamma_k+\dot{\gamma}\,(t-t_{0}),
\end{equation}
where $\gamma_k$ is the zero point of that spectrograph and the linear trend
$\dot{\gamma}$ absorbs companions with orbital periods longer than the RV time
series, with $t_{0}$ the mean RV epoch of the system.

No mass enters the model. Both the astrometric amplitude $\alpha_j$ and the RV
amplitude $K_j$ measure the size $a_{\star,j}$ of the star's orbit, and through
equation~\eqref{eq:massratio} this size fixes only the combination
$m_j/\left(M_\star+m_j\right)^{2/3}$.

\begin{figure*}[!p]
	\centering
	\includegraphics[width=\textwidth,height=0.88\textheight,keepaspectratio]{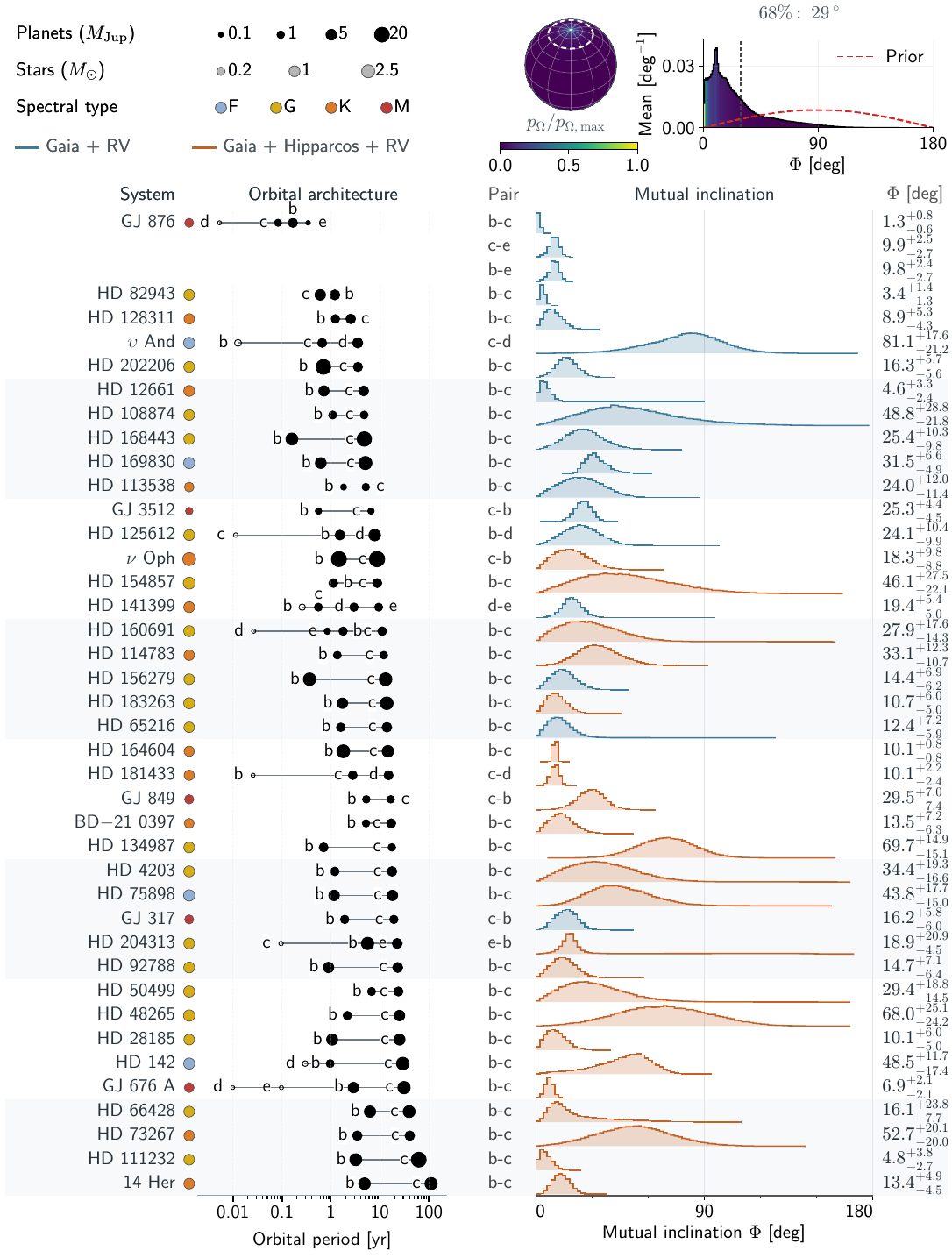}
	\caption{Left: Orbital periods of the planets in our sample consisting of 39
		systems. Open
		planetary markers indicate planets whose astrometric signal is negligible in
		Gaia DR4 but present in the RV time series. Right: Mutual-inclination
		posteriors for 39 systems. Top: the equally weighted average of the
		individual posteriors, shown as a density per unit solid angle on the sphere
		and per degree of mutual inclination in the adjacent panel. The sphere’s
		colour scale is normalized to its maximum. The red dashed curve
		shows the prior. Below: individual-system posteriors. Blue denotes
		fits using Gaia DR4 and RVs; orange denotes fits additionally using
		Hipparcos epoch astrometry.}
	\label{fig:sample_overview}
	\label{mutinc_architecture}
\end{figure*}

\begin{figure*}[t]
	\centering
	\includegraphics[width=0.95\textwidth,height=0.76\textheight,keepaspectratio]{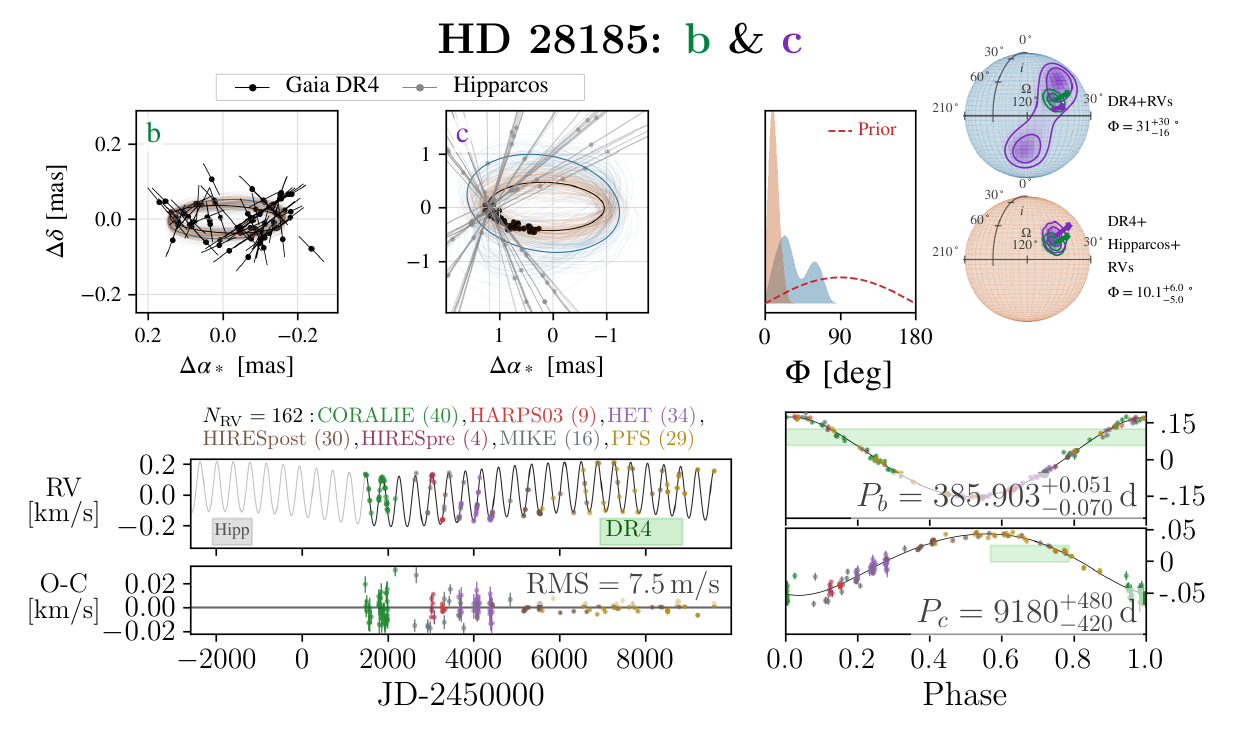}
	\caption{Orbital orientation of HD 28185 b and c recovered from RVs and
		epoch astrometry of Gaia DR4 and Hipparcos. The top panel, from left to
		right: the star's reflex motion induced by planet b and c with their
		fitted model and data with the other planet's signal subtracted,
		posteriors for the mutual orbital inclination and in the last panel the
		confidence intervals of the orbital poles on the unit sphere. Results
		from the fit involving DR4 and RVs are marked in blue, while results
		involving DR4, RVs and Hipparcos are marked in orange. The poles of
		planet b are marked in green and the poles of planet c are marked in
		violet. The lower panels show the RVs in time (left) and phase folded
		(right) onto the orbital periods of the two planets, with the other
		planet's signal subtracted from model and data.}
	\label{fig:rvastro_example_hd28185}
\end{figure*}

\section{Analytic expectations for the mutual-inclination precision}
\label{sec:analytic}

How well the astrometry can constrain the mutual inclination of two orbits
depends on their orientation. The pole of an orbit is the point where its
angular-momentum unit vector $\hat{h}$ pierces the unit sphere, and the mutual
inclination is the great-circle distance between the two poles
(Figure~\ref{fig:pole_sphere}). The inclination $i$ and the node $\Omega$ move a
pole in perpendicular directions: an uncertainty $\sigma_{i}$ moves it by
$\sigma_{i}$ along its meridian, while an uncertainty $\sigma_{\Omega}$ rotates
it about the $z$ axis on a circle of radius $\sin i$ and so moves it by only
$\sin i\,\sigma_{\Omega}$.

The astrometry does not measure $i$ and $\Omega$ directly, but the projection of
each orbit onto the sky, described by the four Thiele--Innes coefficients
(Appendix~\ref{app:ti_campbell}). At each epoch Gaia measures the position of
the star along its scanning direction. If these scan directions are spread
evenly and the orbit is well covered within the observing window, the four
coefficients are measured with one common uncertainty and without correlations
among them. This uncertainty, $\sigma_{\rm TI}$, is twice the per-epoch
along-scan uncertainty divided by the square root of the number of epochs
(Appendix~\ref{app:sigmaTI}). Propagating $\sigma_{\rm TI}$ to $i$ and $\Omega$
(Appendix~\ref{app:prop_angles}) gives
\begin{equation}
	\label{eq:sigma_iOm}
	\sigma_{i}=\frac{\sigma_{\rm TI}\sqrt{1+\cos^{2}i}}{\alpha\sin i},
	\qquad
	\sigma_{\Omega}=\frac{\sigma_{i}}{\sin i},
\end{equation}
with $\hat{i}$ and $\hat{\Omega}$ uncorrelated. The node uncertainty therefore
moves the pole by $\sin i\,\sigma_{\Omega}=\sigma_{i}$, the same distance as the
inclination uncertainty, and each pole is measured with an isotropic
uncertainty disc of radius $\sigma_{i}$.

To first order only the component of a small displacement of either pole along
the great circle that joins the two poles changes $\Phi$. Because the
uncertainty disc of each pole has the same radius in every direction, the
uncertainty of this component is $\sigma_{i}$, whatever the direction of the
great circle. The contributions of the two poles therefore add in quadrature:
\begin{equation}
	\label{eq:sigphi_closed}
	\sigma_{\Phi}^{2}
	=\sigma_{i_1}^{2}+\sigma_{i_2}^{2}
	=\sigma_{\rm TI}^{2}\sum_{k=1,2}\frac{1+\cos^{2}i_{k}}{\left(\alpha_{k}\sin i_{k}\right)^{2}}.
\end{equation}
Neither the node difference $\Delta\Omega=\Omega_1-\Omega_2$ nor the position of
the poles on the sphere enters. For a given $\alpha$, the achievable precision
degrades toward face-on orientations, strongly through $1/(\alpha\sin i)^{2}$
and mildly through $1+\cos^{2}i$. Equation~\eqref{eq:sigphi_closed} holds while
the two poles are separated by clearly more than their uncertainties, that is
for $\Phi$ larger than a few $\sigma_{\Phi}$. Appendix~\ref{app:collapse} treats
nearly coplanar pairs and gives the general propagation for unequal
uncertainties in $i$ and $\Omega$.

As an example, we take a per-epoch along-scan uncertainty of $40~\mu\mathrm{as}$
and the roughly 70 epochs of a DR4 time series of measurements, so that
$\sigma_{\rm TI}\approx2\times40/\sqrt{70}\approx10~\mu\mathrm{as}$. Two
planets, each with $\alpha_k\sin i_k=100~\mu\mathrm{as}$ and $i_k=60^\circ$ (so
$1+\cos^{2}i_k=1.25$), then give
$\sigma_{\Phi}=\sqrt{2\times1.25}\,(10/100)\approx0.16$~rad, about $9^\circ$.

Apart from $\sigma_{\rm TI}$ and the factor $1+\cos^{2}i$, which lies between 1
and 2, all terms in equation~\eqref{eq:sigphi_closed} are known from an RV
solution and a parallax: $\alpha\sin i=\varpi\,K
	P\sqrt{1-e^{2}}/(2\pi\,\mathrm{au})$ by equation~\eqref{eq:K}. We therefore use
equation~\eqref{eq:sigphi_closed} to select our sample
(Section~\ref{sec:Sample}). Equations~\eqref{eq:sigma_iOm} and
\eqref{eq:sigphi_closed} give the uncertainties from the astrometry alone. In a
joint fit of the astrometry and the RVs, the RVs also constrain $\omega$ and
$\alpha\sin i$, which in general reduces the uncertainties of $i$, $\Omega$ and
$\Phi$ (Appendix~\ref{app:rv_pole}).

The propagation of orientation uncertainties into an angular distance on the
sphere is classical in geodetic adjustment on the terrestrial sphere, where the
variance of a computed distance is the sum of the projected variances of its
endpoints \citep[chapter 19 of][]{Ghilani2017} and the uncertainty ellipse of a
measured position goes back to \citet{Bravais1846}.

\section{The sample}
\label{sec:Sample}

We selected our sample from the NASA Exoplanet Archive \citep{Christiansen+2025}
in December 2026. We took all systems with at least two planets orbiting a
single star and computed for every pair of planets the expected uncertainty of
the mutual inclination, $\sigma_\Phi$, from equation~\eqref{eq:sigphi_closed} in
Section~\ref{sec:analytic}, with $1+\cos^{2}i$ set to its largest value, 2. For
the along-scan uncertainty of a single Gaia epoch we took the residual scatter
of the DR4 astrometry \citep{Sahlmann+2026}. We initially kept systems in which
at least one pair has $\sigma_\Phi<1$~rad. Later we removed systems which had
made this initial cut but for which the eventual result led to uncertainties
larger than $0.5$~rad. We left out HR~8799, whose four planets were found by
direct imaging and have no orbits measured from RVs, and HD~62364, whose outer
companion is disputed \citep{Feng+2022,Xiao+2023}.

Our sample consists of 39 systems with companions of minimum masses between
3.59\,$M_\oplus$ and 23.7\,$M_{\rm Jup}$ and orbital periods between 1.9~d and
111~yr. The shortest orbital period and the smallest minimum mass of a planet
whose orbit we fit orientation of are 30~d (GJ 876 c) and 14.2\,$M_\oplus$ (GJ
876 e), respectively. The companions above 13 $M_{\text{Jup}}$ are $\nu$~Oph c,
$\nu$~Oph b, HD 111232 c, HD 202206 b and HD 168443 c.

We downloaded the Gaia DR4 epoch astrometry \citep{Hernandez+2026}, the
along-scan positions measured on the individual CCDs, of all 39 systems from the
Gaia ESA archive (\url{https://gea.esac.esa.int/archive/}), which provides these
data through the DataLink protocol \citep{deBruijne+2026}. For 23 systems, we
additionally include Hipparcos intermediate astrometric data from the 2007
re-reduction \citep{vanLeeuwen2007}, that constrain planets with longer periods.
For all our systems we collected RV measurements from published studies and
public archives to obtain broad temporal coverage for each system, screened for
duplicate observations, and drew primarily on the California Legacy Survey
\citep{Rosenthal+2021}, HARPS-RVBank \citep{Perdelwitz+2024}, DACE, and
literature compilations specific for particular systems.\footnote{The RVs and
	the astrometric data will be made available in electronic form at the CDS.}

\section{Orbit fits}
\label{sec:Orbit fits}

For all systems we first integrated the orbits of the planets with REBOUND
\citep{ReinLiu2012,ReinSpiegel2015} to check whether the interactions between
the planets can be seen in the data. A system needs an N-body model when
independent Keplerian orbits, fitted to the motion of the star, differ
from that motion by more than the typical uncertainty of the RVs or of the Gaia
or Hipparcos positions. For most systems the interactions are too weak
to matter, and we describe the stellar motion as a sum of independent
Keplerian orbits (33 systems). For 6 systems we fit an N-body model instead:
GJ~676~A, GJ~876, HD~82943, HD~128311, HD~169830 and
HD~202206.

In both kinds of fit we model the RVs together with the astrometry. For the Gaia
DR4 astrometry we use the likelihood of ExoPlanetLab \citep{Hobbs2026}. This
likelihood describes the scatter of the along-scan positions measured on the
individual CCDs by a Student-t distribution with $\nu$ degrees of freedom and a
scale equal to the quoted uncertainty of each position times a factor. We fit
$\nu$ and this factor for each star. The heavy tails of the Student-t
distribution give outlying CCD measurements less weight than a Gaussian
distribution would. Following the ExoPlanetLab approach \citep[see
	also][]{Nielsen+2020}, we allow for an offset and a spin between the Hipparcos
and the Gaia reference frames, with Gaussian priors centered on zero and widths
of 0.6~mas and 0.25~mas\,yr$^{-1}$ per axis \citep{Kovalevsky+1997}. As for
Gaia, a Student-t distribution with its own $\nu$ and scale factor describes the
scatter of the Hipparcos abscissae. Each spectrograph has its own RV offset and
a jitter term $s_{{\rm jit},k}$, an extra scatter added in quadrature to the
quoted uncertainties. For some planets the astrometric signal is too small for
Gaia to measure (open symbols in Fig.~\ref{fig:sample_overview}). We keep these
planets in the fits, because their signal is present in the RVs, but fix their
$i$ and $\Omega$.

We adopted the priors described in \citet{Hobbs2026}, including isotropic priors
on the orbital orientations. The Keplerian model is given by
equations~\eqref{eq:rv} and \eqref{eq:rvobs}, and we fit it with
ExoPlanetLab v1.2.0 \citep{Hobbs2026Software}. For the N-body fits we
integrated the orbits with REBOUND and adapted the Gaia likelihood of
ExoPlanetLab to our own code. In the N-body model the stellar
mass sets the absolute scale for the planet--planet interactions and therefore
enters the fit as a parameter with a Gaussian prior based on the published
values (table \ref{tab:system_parameters_hd183263}). We use emcee
\citep{ForemanMackey+2013} to sample the psoterior.

\section{Results}
\label{sec:results}

We obtained mutual-inclination posteriors for our 39-system sample.
Figure~\ref{mutinc_architecture} shows the posteriors from all our fits, Table \ref{tab:system_parameters_hd183263} shows the posterior summary of an example fit. The full table with posteriors of all the fits will be available at the CDS upon journal publication. Several of our systems have mutual-inclination
results in the literature. Below we discuss these systems briefly.

\begin{figure}[!t]
	\centering
	\includegraphics[width=\columnwidth]{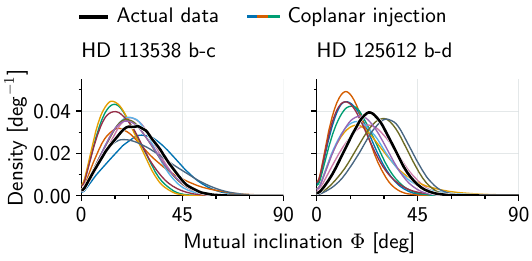}
	\caption{Actual-data posteriors (black) and ten coplanar injection
		recoveries (colored) simulating the quality of the real data, differing only
		in noise realisation for astrometric data, with \(\Phi_{\rm true}=0^\circ\)
		and \(i=90^\circ\), for \textbf{HD 113538} b-c  and \textbf{HD 125612} b-d.}
	\label{fig:coplanar_injection_recovery}
\end{figure}

\begin{figure*}[!t]
	\centering\includegraphics[width=\textwidth,height=0.82\textheight,keepaspectratio]{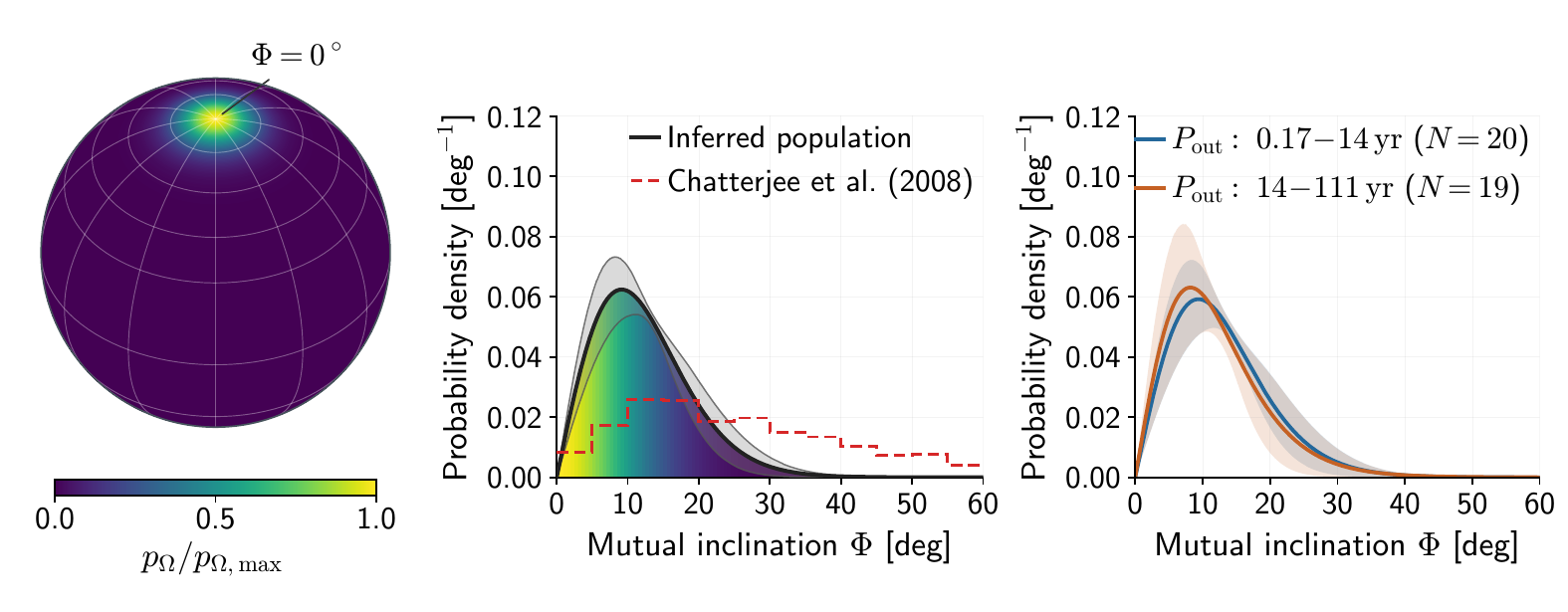}
	\caption{Inferred mutual-inclination population from all 39 planet pairs
		displayed in Figure~\ref{mutinc_architecture}. Left: the HBM-inferred
		distribution of orbital orientations on the sphere, with color showing
		probability density per unit solid angle normalized to its maximum. Center: the inferred
		mutual-inclination probability density,
		compared with population expected from the planet--planet-scattering
		simulations of \citet{Chatterjee+2008}, which differs. Right:
		mutual-inclination distributions inferred separately for the 19 systems with
		outer-planet periods shorter than 13.8 yr (blue) and the 20 systems with
		longer periods (orange). The two inferred distributions are consistent
		within their uncertainties.}
	\label{fig:mutinc_hbm_fisher_combined}
\end{figure*}

\begin{itemize}
	\item  For \textbf{\boldmath$\upsilon$~And} c--d we get $\Phi=81^{+18}_{-21}{}^\circ$. The host star lies in Gaia's very bright regime
($G=3.97$; \citealt{Sahlmann+2026}). The median formal
along-scan uncertainty is $0.15$~mas per field-of-view
transit, while our fitted Student-t noise model gives
$\nu=3.02^{+0.47}_{-0.39}$, indicating
substantial departures from Gaussian errors. This can contribute to the conflict with an
	      earlier measurement by \citet{McArthur+2010}, who combined RVs with
	      \textit{HST}/FGS astrometry and measured a mutual inclination of
	      $29.9\pm1.0^\circ$. Our fit favors \(i_c\simeq55^\circ\) and
	      \(i_d\simeq98^\circ\), compared with approximately \(8^\circ\) and
	      \(24^\circ\) in the HST/FGS solution, while the ascending nodes differ
	      by approximately \(44^\circ\) for planet c and \(13^\circ\) for planet
	      d.

	\item For \textbf{HD 28185} b–c, \citet{Feng+2025}
	      previously fitted both planets’ orbital orientations using RVs and
	      Hipparcos–Gaia DR2/DR3 astrometry. They obtained a bimodal outer-planet
	      orientation, neither of which was aligned with the inner planet. Our joint analysis
	      of RVs, Gaia DR4 epoch astrometry and Hipparcos instead favors an aligned
	      configuration. We obtain \(\Phi=10.1^{+6.0}_{-5.0}{}^\circ\). Our results are
	      visualized in Figure~\ref{fig:rvastro_example_hd28185}.

	\item \citet{XiaoFeng2025} obtained for \textbf{14 Her} b–c a mutual inclination of
	      \(35.3^{+6.8}_{-7.3}{}^\circ\), from RVs, Hipparcos, Gaia DR2/DR3 and JWST
	      astrometry. By adding Gaia DR2, they excluded the retrograde one of the two
	      solutions found by \citet{BardalezGagliuffi+2025}. We obtain a prograde aligned
	      configuration with $\Phi=$\(13.4^{+4.9}_{-4.5}{}^\circ\).

	\item For \textbf{HD~164604}~b--c, \citet{Xiao+2026} combined RVs with \textit{Hipparcos}
	      intermediate astrometric data and \textit{Gaia} DR2/DR3 and found two
	      alternative configurations, with mutual inclinations of
	      $5.0^{+3.7}_{-2.2}{}^\circ$ and $162.1^{+7.1}_{-4.7}{}^\circ$, and tentatively favored the
	      retrograde configuration based on dynamical stability. Our result
	      ($\Phi=10.1\pm0.8^\circ$) instead favors prograde orbits with a modest mutual
	      tilt.

	\item For \textbf{GJ~876}, \citet{BeanSeifahrt2009} combined RVs with \textit{HST}/FGS
	      astrometry and found a mutual inclination of \(5.0^{+3.9}_{-2.3}{}^\circ\)
	      between planets b and c. Their astrometry fixed the node of b and decided between
	      $i$ and $180^\circ-i$, while the inclinations and the orientation of c came from
	      the planet--planet interactions in the RVs.
	      \citet{Nelson+2016} fitted the RVs alone with an N-body model and, by requiring
	      long-term stability, constrained the mutual inclinations to below $2.60^\circ$
	      for b--c and below $7.87^\circ$ for b--e (99\% credible intervals). In contrast,
	      the solution of \citet{GaiaCollaborationSozzetti+2026}, published with Gaia DR4,
	      yields a mutual inclination of approximately \(36^\circ\) from Keplerian fits. We
	      obtain \(\Phi=1.3^{+0.8}_{-0.6}{}^\circ\) for b--c, consistent with
	      \citet{BeanSeifahrt2009} and below the limit of \citet{Nelson+2016},
	      \(\Phi=9.8^{+2.4}_{-2.7}{}^\circ\) for b--e, just above the stability limit of
	      \citet{Nelson+2016}, and \(\Phi=9.9^{+2.5}_{-2.7}{}^\circ\) for c--e. In our fit the Gaia DR4 astrometry measures the
	      orbits of both b and c. The astrometric signal of e is near the detection limit
	      of Gaia, and its orientation is constrained mainly by the planet--planet
	      interactions in the RVs.

	\item \citet{GaiaCollaborationSozzetti+2026} additionally reported mutual inclinations
	      from joint fits to Gaia DR4 astrometry and ground-based RVs for 10 more systems,
	      7 of which are in our sample.
	      Their analysis and ours indicate low mutual inclinations for HD 12661 b–c, HD
		      128311 b–c and HD 202206 b–c. We obtain smaller tilts for HD 82943 b–c and HD
		      169830 b–c, and particularly for HD 168443 b–c, for which we find
	      \(\Phi=25.4^{+10.3}_{-9.8}{}^\circ\), compared with approximately \(59^\circ\)
	      in the Gaia analysis. Conversely, our result for GJ 3512 b–c,
	      \(\Phi=25.3^{+4.4}_{-4.5}{}^\circ\), is somewhat larger than their value of
	      approximately \(17^\circ\). The discrepancy can be due to the fact that HD
		      168443 b and GJ 3512 b have a low ratio of signal to astrometric measurement uncertainty and
	      n-body treatment matters for HD 82943.

	\item \textbf{HD 169830} hosts two giant planets with periods of 0.62 and 5.0~yr. We
	      find a mutual inclination of $32\pm6^\circ$ but regard this
	      misalignment as tentative. Such a result should rest on particularly
	      good data, whereas here it depends on the inner planet, which Gaia
	      detects at only about five times its uncertainty, and the Gaia noise
	      of this star is the most strongly non-Gaussian of all stars we fitted
	      with N-body models (Student-t with $\nu=2.44$).

	\item The mutual-inclination measurements for \textbf{HD~113538} b--c and \textbf{HD~125612} b--d,
	      \(24.0^{+12.0}_{-11.4}{}^\circ\) and \(24.1^{+10.4}_{-9.9}{}^\circ\),
	      respectively, should not by themselves be interpreted as misalignment. We tested
	      these results through injection tests: Simulated DR4 data for coplanar orbits seen edge-on, as is largely the case for these two systems, can yield comparable recovered mutual inclinations
	      (Fig.~\ref{fig:coplanar_injection_recovery}).   

\end{itemize}

In general, the posteriors for mutual inclinations poorly constrained by the data are driven by the $\sin{\Phi}$ prior: a mutual inclination of $90^{+43}_{-43}{}^{\circ}$ would be recovered for unconstrained tilt. Most of our fits that allow a substantial misalignment are poorly constrained by the data and driven by the prior. We do not find a single system for which we can say the data reliably point to a substantial misalignment or retrograde motion, and all of the more precise measurements tend to favour alignment.

We used a hierarchical Bayesian model (HBM) to combine the
mutual-inclination posteriors of all 39 planet pairs displayed in
Figure~\ref{mutinc_architecture} and infer their population distribution. For GJ 876, planet pair b-c enters the fit.
The
population is described with an aligned Fisher model \citep{Fisher1953},
\begin{equation}
	p(\Phi\mid\kappa) =
	\frac{\kappa\exp(\kappa\cos\Phi)\sin\Phi}{2\sinh\kappa},
	\qquad 0\leq\Phi\leq\pi.
\end{equation}
We report the angular width $\sigma_{\Phi}=\kappa^{-1/2}$ and
we used a uniform
prior on $\sigma_{\Phi}$. The population likelihood was obtained by dividing out
the isotropic orientation interim prior used in the individual orbital fit. The
fitted population width is $\sigma_\Phi = 9.6^{+1.5}_{-1.3}\,^\circ$.
Figure~\ref{fig:mutinc_hbm_fisher_combined} shows the inferred population.

We also fitted a mixture of two aligned Fisher distributions and a truncated
zero-centered Gaussian. We adopted uniform priors on the angular widths and, for
the Fisher mixture, a uniform prior on the mixture fraction,
$f\sim\mathcal{U}(0,1)$. The Gaussian width was $15.2^{+3.2}_{-2.6}\,^\circ$.
We do not find that these to be preferred by the data.

We also fitted the model separately to systems with outer-planet
periods of 0.17–14 yr (\(N=20\)) and 14–111 yr (\(N=19\)). We find the distributions indistinguishable, the inferred Fisherwidths are \(10.0^{+2.0}_{-1.7}\)° and \(9.3^{+2.7}_{-2.1}\)°, respectively
(Figure~\ref{fig:mutinc_hbm_fisher_combined}, right panel) 

\section{Discussion and conclusions}
\label{sec:discussion_conclusion}

Most of the 39 pairs of planets for which we measured mutual inclinations have
nearly coplanar orbits, as do the planets of the Solar System. Their mutual
inclinations follow a Fisher distribution with a width of
$9.6^{+1.5}_{-1.3}\,^\circ$
(Section~\ref{sec:results}).\footnote{\interfootnotelinepenalty=10000\relax
	During the final stage of preparing this manuscript,
	\citet{LammersDR4Coplanarity} and \citet{GaiaCLS2} posted studies on the arXiv
	that also combine Gaia DR4 astrometry with RVs to measure the mutual
	inclinations of giant planets, for 34 and 16 planet pairs, respectively. Both
	studies find that most of their planet pairs have nearly coplanar orbits, as we
	do. Their samples overlap with ours but are not the same. In addition to Gaia
	DR4 astrometry and RVs, we used Hipparcos epoch astrometry, which allowed us to
	measure mutual inclinations for pairs whose outer planet has an orbital period
	of several decades, and we found low mutual inclinations in several of these
	systems.} The predominance of low mutual inclinations is consistent with giant
planets forming in a common disk and retaining, or later recovering, nearly
aligned orbits.

In the planet--planet scattering simulations of \citet{Chatterjee+2008}, the
surviving pairs of giant planets have a broader distribution of mutual
inclinations than we infer (Figure~\ref{fig:mutinc_hbm_fisher_combined}). Our
sample, however, contains only pairs of planets with orbital periods of about a
month or longer, the shortest being that of GJ~876~c (30~d). Systems in which
scattering left a single giant planet cannot enter our sample, which requires at
least two planets. Our sample contains a hot Jupiter, $\upsilon$~And~b, but its
astrometric signal is negligible in Gaia DR4 (Figure~\ref{fig:sample_overview}),
and we measured no mutual inclination involving it. Our results therefore do
not constrain the history of systems with hot Jupiters or with a single giant
planet.

The pairs of giant planets in our sample seem more closely aligned with each
other than small inner planets are with outer giant planets. For 19 systems with
a transiting inner planet and an outer giant planet, \citet{XiaoTeng+2026}
inferred a Rayleigh scale of $15.8^{+2.8}_{-2.6}\,\deg$ for the minimum mutual
inclinations, larger than the width of our Fisher distribution,
$9.6^{+1.5}_{-1.3}\,^\circ$ (at small angles, a Fisher distribution with
concentration $\kappa$ is close to a Rayleigh distribution with scale
$\kappa^{-1/2}$, the width we report). \citet{XuanWyatt2020} found strongly
misaligned inner and outer orbits in $\pi$~Men and HAT-P-11. Both studies
suggest scattering among giant planets as a possible origin of the mutual
inclinations between inner and outer orbits.

The width of our Fisher distribution is about twice the mutual inclinations of
$\lesssim5^\circ$ estimated for the compact systems of small planets found by
Kepler and TESS
\citep[e.g.,][]{TremaineDong2012,Fabrycky+2014,Xie+2016,HermanZhuWu2019}, so
pairs of giant planets on wider orbits appear somewhat less tightly aligned than
these compact systems.

With Gaia astrometry from the full 10.5 years of the mission (DR5), and with new
RVs for selected systems, the orbits could be determined better, in particular
those of the long-period planets. 
These data could show whether the pairs with large but uncertain mutual
inclinations are misaligned, and whether a small fraction of pairs of giant
planets has mutual inclinations as large as those produced by planet--planet
scattering. They could also show whether the Solar System, in which Jupiter and
Saturn are inclined by only $1.26^\circ$ relative to each other, is typical
of systems with several giant planets.

\begin{acknowledgements}
	We thank the Gaia team for their work on the Gaia mission and on Gaia DR4.
	We thank Marcus Marcussen, Caleb Lammers and Josh Winn for helpful
	discussions. Software: astropy \citep{AstropyCollaboration+2022}, emcee
	\citep{ForemanMackey+2013}, NumPy \citep{Harris+2020}, ArviZ
	\citep{Kumar+2019}, SciPy \citep{Virtanen+2020}, corner.py
	\citep{ForemanMackey2016}, Matplotlib \citep{Hunter2007}, ExoPlanetLab
	\citep{Hobbs2026Software}, REBOUND \citep{ReinLiu2012}. The numerical
	results presented in this work were obtained at the Centre for Scientific
	Computing, Aarhus (CSCAA). This publication makes use of The Data \&
	Analysis Center for Exoplanets (DACE), which is a facility based at the
	University of Geneva (CH) dedicated to extrasolar planets data
	visualisation, exchange and analysis. DACE is a platform of the Swiss
	National Centre of Competence in Research (NCCR) PlanetS, federating the
	Swiss expertise in Exoplanet research. The DACE platform is available at
	\url{https://dace.unige.ch}. This work has made use of data from the
	European Space Agency (ESA) mission Gaia
	(\url{https://www.cosmos.esa.int/gaia}), processed by the Gaia Data
	Processing and Analysis Consortium (DPAC,
	\url{https://www.cosmos.esa.int/web/gaia/dpac/consortium}). Funding for the
	DPAC has been provided by national institutions, in particular the
	institutions participating in the Gaia Multilateral Agreement. This research
	has made use of the NASA Exoplanet Archive, which is operated by the
	California Institute of Technology, under contract with the National
	Aeronautics and Space Administration under the Exoplanet Exploration
	Program. This research has made use of the Astrophysics Data System, funded
	by NASA under Cooperative Agreement 80NSSC21M0056.
	K.K.K. and S.H.A. acknowledge support from the Independent Research Fund Denmark
	(Danmarks Frie Forskningsfond) through grant 5241-00072B.
\end{acknowledgements}

\bibliographystyle{aa}
\bibliography{references,table2_references}

\begin{appendix}

	\renewcommand*{\theHequation}{appendix.\Alph{section}.\arabic{equation}}
	\section{Thiele--Innes--Campbell transformations and uncertainty propagation}
	\label{app:ti_campbell}

	The fit does not measure the angles $i$ and
	$\Omega$ directly; it measures the projection of the orbit onto the sky. We
	therefore work in the basis of that projection, the four Thiele--Innes
	coefficients $(A_j,B_j,F_j,G_j)$ \citep[e.g.][]{WrightHoward2009}
	\begin{align*}
		A_j & = \alpha_j\left(\cos\Omega_j\cos\omega_j-\sin\Omega_j\sin\omega_j\cos i_j\right),  \\
		B_j & = \alpha_j\left(\sin\Omega_j\cos\omega_j+\cos\Omega_j\sin\omega_j\cos i_j\right),  \\
		F_j & = -\alpha_j\left(\cos\Omega_j\sin\omega_j+\sin\Omega_j\cos\omega_j\cos i_j\right), \\
		G_j & = \alpha_j\left(-\sin\Omega_j\sin\omega_j+\cos\Omega_j\cos\omega_j\cos i_j\right).
	\end{align*}
	Together, the four coefficients form the $2\times2$ linear transformation from
	the orbital plane to the sky plane. They encode the four Campbell elements, the
	angular semimajor axis $\alpha_j$ and the orientation angles
	$(\omega_j,\,\Omega_j,\,i_j)$. Acting on
	the Keplerian coordinates $X_j,\,Y_j$ in the orbital plane
	(Section~\ref{sec:Orbit Model}), they give the offsets of the star in right
	ascension and declination,
	\begin{equation}
		\label{eq:TI_projection}
		\begin{pmatrix}\Delta\alpha_{*,j} \\ \Delta\delta_j\end{pmatrix}
		=
		\begin{pmatrix} B_j & G_j \\ A_j & F_j \end{pmatrix}
		\begin{pmatrix} X_j \\ Y_j \end{pmatrix}.
	\end{equation}

	The inverse transformation is obtained as follows.  Define
	\[
		q_j = A_j^2+B_j^2+F_j^2+G_j^2,
		\qquad
		d_j = A_jG_j-B_jF_j .
	\]
	Then
	\begin{equation}
		\label{Thiele-Innes-SemiMajorAxis}
		\alpha_j^2
		=
		\frac{1}{2}
		\left[
			q_j+\sqrt{q_j^2-4d_j^2}
			\right],
	\end{equation}
	and
	\[
		\cos i_j = \frac{d_j}{\alpha_j^2},
		\qquad
		i_j = \arccos\left(\frac{d_j}{\alpha_j^2}\right).
	\]
	The angular inverse follows from the combinations
	\begin{align}
		A_j+G_j
		 & =
		\alpha_j(1+\cos i_j)\cos(\Omega_j+\omega_j), \label{eq:TIcombos} \\
		B_j-F_j
		 & =
		\alpha_j(1+\cos i_j)\sin(\Omega_j+\omega_j),                     \\
		A_j-G_j
		 & =
		\alpha_j(1-\cos i_j)\cos(\Omega_j-\omega_j),                     \\
		B_j+F_j
		 & =
		\alpha_j(1-\cos i_j)\sin(\Omega_j-\omega_j).
	\end{align}
	Thus, away from the face-on singularities, define
	\[
		\Theta_{+,j}
		=
		\operatorname{atan2}(B_j-F_j,A_j+G_j),
		\qquad
		\Theta_{-,j}
		=
		\operatorname{atan2}(B_j+F_j,A_j-G_j),
	\]
	where \(\operatorname{atan2}(y,x)\) gives the quadrant-aware angle of
	the vector \((x,y)\).  One Campbell representative is then
	\[
		\Omega_j
		=
		\frac{1}{2}
		\left(
		\Theta_{+,j}+\Theta_{-,j}
		\right),
		\qquad
		\omega_j
		=
		\frac{1}{2}
		\left(
		\Theta_{+,j}-\Theta_{-,j}
		\right).
	\]

	\subsection{The uncertainty of the coefficients}
	\label{app:sigmaTI}

	Each epoch contributes one number, the projection of the sky offsets
	onto the scan direction of epoch $n$, at the scan angle $\psi_n$
	(measured from north toward east), with
	uncertainty $\sigma_{\rm AL}$. In this measurement, for fixed $P_j$, $e_j$
	and $M_{0,j}$, the coefficient
	$A_j$ multiplies the known function $\cos\psi_n\,X_j(t_n)$, $F_j$
	multiplies $\cos\psi_n\,Y_j(t_n)$, and $B_j$ and $G_j$ multiply the
	same functions with $\sin\psi_n$. For a linear model with Gaussian
	noise the covariance of the fitted parameters is
	$\sigma_{\rm AL}^{2}\,(M^{\top}M)^{-1}$, where the design matrix $M$
	holds these functions, one row per epoch and one column per parameter
	\citep[e.g.][]{Ghilani2017}.

	For many epochs the entries of $M^{\top}M/N_{\rm ast}$, with
	$N_{\rm ast}$ the number of epochs, approach averages over the epochs.
	Scan angles without a preferred direction and independent of the orbital
	phase give
	$\langle\cos^{2}\psi\rangle=\langle\sin^{2}\psi\rangle=1/2$ and
	$\langle\sin\psi\cos\psi\rangle=0$, and an orbit covered uniformly
	in time gives $\langle X^{2}\rangle=\langle Y^{2}\rangle=1/2$ and
	$\langle XY\rangle=0$ for $e=0$. The block of the four coefficients
	then approaches $(N_{\rm ast}/4)\,\mathbf{1}$, with $\mathbf{1}$ the
	identity matrix, so that, neglecting the correlations with the parallax and
	the proper motion,
	\begin{equation}
		\label{eq:sigmaTI_ideal}
		\mathrm{cov}(A_j,B_j,F_j,G_j)=\sigma_{\rm TI}^{2}\,\mathbf{1},
		\qquad
		\sigma_{\rm TI}=\frac{2\,\sigma_{\rm AL}}{\sqrt{N_{\rm ast}}}.
	\end{equation}
	The equal diagonal entries state the equal uncertainties, and the
	vanishing off-diagonal entries state the absence of correlations. The
	factor 4 is the product of two factors of 2, one because each
	one-dimensional scan measures only one projection of the two-dimensional
	position and one because the orbit functions $X_j$ and $Y_j$ carry mean
	square $1/2$.

	\subsection{Propagation to the Campbell angles}
	\label{app:prop_angles}

	The combinations of equation~\eqref{eq:TIcombos} and the following
	three lines carry the orientation in polar form. Their moduli,
	$\alpha_j(1\pm\cos i_j)$, fix $\alpha_j$ and $i_j$, and their phases
	are $\Omega_j\pm\omega_j$. With the covariance of
	equation~\eqref{eq:sigmaTI_ideal} each combination has the variance
	$2\sigma_{\rm TI}^{2}$, and the pair $(A_j+G_j,\,B_j-F_j)$ decouples
	from the pair $(A_j-G_j,\,B_j+F_j)$ because
	$\mathrm{cov}(A_j+G_j,A_j-G_j)=\mathrm{var}(A_j)-\mathrm{var}(G_j)=0$,
	which requires the equal variances. Each pair is a planar vector whose
	tip scatters isotropically with the per-axis width
	$\sqrt{2}\,\sigma_{\rm TI}$. Its modulus therefore carries the
	uncertainty $\sqrt{2}\,\sigma_{\rm TI}$, its phase the uncertainty
	$\sqrt{2}\,\sigma_{\rm TI}$ divided by the modulus, and the two are
	uncorrelated at first order.

	Write $u=\alpha(1+\cos i)$ and $v=\alpha(1-\cos i)$ for the two
	moduli, dropping the planet index. First-order propagation of the two
	independent modulus uncertainties through $\cos i=(u-v)/(u+v)$ gives
	\begin{equation}
		\mathrm{var}(\cos i)
		=2\sigma_{\rm TI}^{2}\,\frac{4\left(u^{2}+v^{2}\right)}{(u+v)^{4}}
		=\frac{\sigma_{\rm TI}^{2}\left(1+\cos^{2}i\right)}{\alpha^{2}},
	\end{equation}
	using $u+v=2\alpha$ and $u^{2}+v^{2}=2\alpha^{2}(1+\cos^{2}i)$. With
	$\mathrm{d}\cos i=-\sin i\,\mathrm{d}i$, dividing by $\sin^{2}i$
	yields the first part of equation~\eqref{eq:sigma_iOm}. The node
	follows from the phases, $\Omega=(\Theta_{+}+\Theta_{-})/2$, so
	\begin{equation}
		\mathrm{var}(\Omega)
		=\frac{1}{4}\left[\frac{2\sigma_{\rm TI}^{2}}{u^{2}}
			+\frac{2\sigma_{\rm TI}^{2}}{v^{2}}\right]
		=\frac{\sigma_{\rm TI}^{2}\left(1+\cos^{2}i\right)}{\alpha^{2}\sin^{4}i},
	\end{equation}
	which is $\sigma_{\Omega}=\sigma_{i}/\sin i$, the second part of
	equation~\eqref{eq:sigma_iOm}. The inclination is built from the moduli
	and the node from the phases, so $\hat{i}$ and $\hat{\Omega}$ are
	uncorrelated. Both parts of equation~\eqref{eq:sigma_iOm} hold while the
	smaller modulus, $\alpha(1-|\cos i|)$, is large compared with $\sigma_{\rm TI}$.

	\subsection{The collapse of the general propagation and the coplanar limit}
	\label{app:collapse}

	When the single-orbit uncertainties do not obey equation~\eqref{eq:sigma_iOm},
	the general first-order propagation, obtained from
	equation~\eqref{eqmutincl} for anisotropic and uncorrelated uncertainties in the
	four orientation angles, must be used instead:
	\begin{equation}
		\label{eq:sigphi}
		\sigma_{\Phi}^{2}\sin^{2}\Phi
		=
		a_{1}^{2}\,\sigma_{i_1}^{2}
		+
		a_{2}^{2}\,\sigma_{i_2}^{2}
		+
		b^{2}\left(\sigma_{\Omega_1}^{2}+\sigma_{\Omega_2}^{2}\right),
	\end{equation}
	with
	\[
		\begin{aligned}
			a_{1} & =\sin i_1\cos i_2-\cos i_1\sin i_2\cos\Delta\Omega, \\
			a_{2} & =\sin i_2\cos i_1-\cos i_2\sin i_1\cos\Delta\Omega, \\
			b     & =\sin i_1\sin i_2\sin\Delta\Omega.
		\end{aligned}
	\]
	The coefficients $a_{1}$, $a_{2}$, and $b$ are the projection onto the joining
	great circle, written in the angles: node uncertainties enter suppressed by
	$\sin i$, and for $\Delta\Omega=0$ the node terms vanish. The factor
	$\sin^{2}\Phi$ on the left appears because equation~\eqref{eqmutincl} determines
	$\cos\Phi$ rather than $\Phi$ itself. When the single-orbit uncertainties do obey
	equation~\eqref{eq:sigma_iOm}, inserting $\sigma_{\Omega_k}=\sigma_{i_k}/\sin i_k$ into
	equation~\eqref{eq:sigphi} makes the coefficients of $\sigma_{i_1}^{2}$ and
	$\sigma_{i_2}^{2}$ both equal to $\sin^{2}\Phi$, by equation~\eqref{eqmutincl},
	and equation~\eqref{eq:sigphi} reduces to equation~\eqref{eq:sigphi_closed}.

	Once the uncertainties are of the same order as the separation,
	the direction from one measured pole to the other swings from one measurement to
	the next, and for a coplanar (or antiparallel) pair no direction is preferred at
	all. For a coplanar pair the measured $\Phi$ follows a Rayleigh distribution
	with scale $\sigma_{\Phi}$: a mutual inclination
	can only be positive, so the noise pushes small values outward, and a truly
	coplanar pair is measured with the median $\Phi\approx1.18\,\sigma_{\Phi}$ and the
	standard deviation $0.66\,\sigma_{\Phi}$. The $\sigma_{\Phi}$ of
	equation~\eqref{eq:sigphi_closed} keeps its meaning, as the scale of this
	distribution rather than as a Gaussian width. A measured $\Phi$ of order
	$\sigma_{\Phi}$ is therefore not by itself evidence for misalignment.
	The Rayleigh distribution plays the same part in the
	statistics of stellar obliquities
	\citep[e.g.][]{FabryckyWinn2009,MarcussenAlbrecht2022}.

	\subsection{What radial velocities add to a single pole}
	\label{app:rv_pole}

\begin{figure}[t]
		\centering
		\includegraphics[width=\columnwidth]{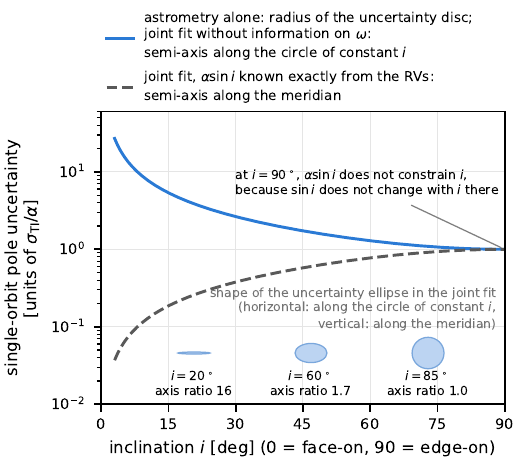}
		\caption{\textbf{What radial velocities add to a single pole.} Uncertainty of a
			pole, in units of $\sigma_{\rm TI}/\alpha$, against the inclination. Solid curve:
			radius of the isotropic uncertainty disc from the astrometry alone,
			equation~\eqref{eq:sigma_iOm}. In a joint fit without information on $\omega$,
			this radius remains the semi-axis along the circle of constant inclination.
			Dashed curve: semi-axis along the meridian in a joint fit with exactly known
			$\alpha\sin i$ and no information on $\omega$. The insets show the shape of the
			uncertainty ellipse with these two semi-axes at $i=20^\circ$, $60^\circ$ and
			$85^\circ$.\label{fig:pole_ellipse}}
	\end{figure}

	In a joint fit of the astrometry and the RVs, the RVs constrain $\alpha\sin i$,
	which together with the astrometric measurement of $\alpha$ constrains $i$. The
	RVs also measure $\omega$, which enters the astrometric orbit as well, and so
	constrain $\Omega$. The isotropic uncertainty disc of
	equation~\eqref{eq:sigma_iOm} therefore in general becomes an ellipse
	(Figure~\ref{fig:pole_ellipse}). The single-orbit uncertainties then no longer
	obey equation~\eqref{eq:sigma_iOm}, and $\sigma_{\Phi}$ follows from
	equation~\eqref{eq:sigphi}.

	\onecolumn
	\section{Posterior summaries}
	\label{app:system_parameters}
	\setcounter{table}{0}
	\renewcommand{\thetable}{\thesection\arabic{table}}
	\begin{table}[!ht]
		\normalsize
		\centering
		\begingroup
		\newcommand{\OrbitTableMeasure}[2]{\setbox0=\vbox{\normalsize#2}\expandafter\edef\csname OrbitTableWidth#1\endcsname{\the\wd0}}
		\newcommand{\OrbitTableEstimate}[4]{\makebox[\csname OrbitTableWidthValue#1\endcsname][r]{$#2$}\makebox[\csname OrbitTableWidthError#1\endcsname][l]{${}_{-#3}^{+#4}$}}
		\OrbitTableMeasure{Value1}{\hbox{$1.71144$}\hbox{$113.69$}\hbox{$0.3792$}\hbox{$232.45$}\hbox{$0.1010$}\hbox{$55.7$}\hbox{$252.2$}\hbox{$0.08556$}\hbox{$4.49$}\hbox{$1.510$}}
		\OrbitTableMeasure{Error1}{\hbox{${}_{-0.00032}^{+0.00032}$}\hbox{${}_{-0.57}^{+0.58}$}\hbox{${}_{-0.0039}^{+0.0038}$}\hbox{${}_{-0.73}^{+0.72}$}\hbox{${}_{-0.0062}^{+0.0071}$}\hbox{${}_{-5.2}^{+5.9}$}\hbox{${}_{-6.4}^{+6.2}$}\hbox{${}_{-0.00042}^{+0.00041}$}\hbox{${}_{-0.30}^{+0.34}$}\hbox{${}_{-0.022}^{+0.021}$}}
		\OrbitTableMeasure{Value2}{\hbox{$13.756$}\hbox{$206.7$}\hbox{$0.0611$}\hbox{$293.3$}\hbox{$0.955$}\hbox{$49.0$}\hbox{$260.7$}\hbox{$0.08533$}\hbox{$10.61$}\hbox{$6.067$}}
		\OrbitTableMeasure{Error2}{\hbox{${}_{-0.083}^{+0.080}$}\hbox{${}_{-6.2}^{+6.3}$}\hbox{${}_{-0.0062}^{+0.0062}$}\hbox{${}_{-5.7}^{+5.7}$}\hbox{${}_{-0.034}^{+0.035}$}\hbox{${}_{-2.2}^{+2.4}$}\hbox{${}_{-3.0}^{+2.9}$}\hbox{${}_{-0.00061}^{+0.00059}$}\hbox{${}_{-0.47}^{+0.49}$}\hbox{${}_{-0.090}^{+0.088}$}}
		\OrbitTableMeasure{Value3}{\hbox{$10.7$}\hbox{$18.331$}\hbox{$0.00963$}\hbox{$-0.02039$}\hbox{$-0.0226$}\hbox{$3.68$}\hbox{$3.26$}\hbox{$3.25$}\hbox{$6.4$}\hbox{$0.972$}\hbox{$26$}\hbox{$0.945$}}
		\OrbitTableMeasure{Error3}{\hbox{${}_{-5.0}^{+6.0}$}\hbox{${}_{-0.013}^{+0.013}$}\hbox{${}_{-0.00061}^{+0.00061}$}\hbox{${}_{-0.00070}^{+0.00068}$}\hbox{${}_{-0.0033}^{+0.0033}$}\hbox{${}_{-0.28}^{+0.29}$}\hbox{${}_{-0.30}^{+0.35}$}\hbox{${}_{-0.49}^{+0.58}$}\hbox{${}_{-1.1}^{+1.5}$}\hbox{${}_{-0.037}^{+0.039}$}\hbox{${}_{-16}^{+39}$}\hbox{${}_{-0.081}^{+0.083}$}}
		\setlength{\tabcolsep}{3pt}
		\renewcommand{\arraystretch}{1.25}
		\caption{Adopted stellar masses and posteriors for our fits.\label{tab:system_parameters_hd183263}}
		\begin{tabular}{@{}lcc@{}}
			\hline\hline
			\multicolumn{1}{c}{Parameter}           & \multicolumn{1}{c}{HD~183263 b}                                        & \multicolumn{1}{c}{HD~183263 c}                   \\
			Stellar mass $M_\star$ ($M_\odot$)      & \multicolumn{2}{c}{$1.17\pm0.05$}                                                                                          \\
			                                        & \multicolumn{2}{c}{\citep{Rosenthal+2021}}                                                                                 \\
			\multicolumn{3}{l}{\textit{Orbital parameters}}                                                                                                                      \\
			$P$ (yr)                                & \OrbitTableEstimate{1}{1.71144}{0.00032}{0.00032}                      & \OrbitTableEstimate{2}{13.756}{0.083}{0.080}      \\
			$M_0$ (J2017.5) (deg)                   & \OrbitTableEstimate{1}{113.69}{0.57}{0.58}                             & \OrbitTableEstimate{2}{206.7}{6.2}{6.3}           \\
			$e$                                     & \OrbitTableEstimate{1}{0.3792}{0.0039}{0.0038}                         & \OrbitTableEstimate{2}{0.0611}{0.0062}{0.0062}    \\
			$\omega_1$ (deg)                        & \OrbitTableEstimate{1}{232.45}{0.73}{0.72}                             & \OrbitTableEstimate{2}{293.3}{5.7}{5.7}           \\
			$\alpha$ (mas)                          & \OrbitTableEstimate{1}{0.1010}{0.0062}{0.0071}                         & \OrbitTableEstimate{2}{0.955}{0.034}{0.035}       \\
			$i$ (deg)                               & \OrbitTableEstimate{1}{55.7}{5.2}{5.9}                                 & \OrbitTableEstimate{2}{49.0}{2.2}{2.4}            \\
			$\Omega$ (deg)                          & \OrbitTableEstimate{1}{252.2}{6.4}{6.2}                                & \OrbitTableEstimate{2}{260.7}{3.0}{2.9}           \\
			$K_1$ (km s$^{-1}$)                     & \OrbitTableEstimate{1}{0.08556}{0.00042}{0.00041}                      & \OrbitTableEstimate{2}{0.08533}{0.00061}{0.00059} \\
			$M_2$ ($M_{\rm Jup}$)                   & \OrbitTableEstimate{1}{4.49}{0.30}{0.34}                               & \OrbitTableEstimate{2}{10.61}{0.47}{0.49}         \\
			$a$ (AU)                                & \OrbitTableEstimate{1}{1.510}{0.022}{0.021}                            & \OrbitTableEstimate{2}{6.067}{0.090}{0.088}       \\
			$\Phi$ (deg)                            & \multicolumn{2}{c}{\OrbitTableEstimate{3}{10.7}{5.0}{6.0}}                                                                 \\
			\multicolumn{3}{l}{\textit{Nuisance parameters}}                                                                                                                     \\
			$\varpi$ (mas)                          & \multicolumn{2}{c}{\OrbitTableEstimate{3}{18.331}{0.013}{0.013}}                                                           \\
			$\gamma_{\rm APF/Levy}$ (km s$^{-1}$)   & \multicolumn{2}{c}{\OrbitTableEstimate{3}{0.00963}{0.00061}{0.00061}}                                                      \\
			$\gamma_{\rm HIRES,post}$ (km s$^{-1}$) & \multicolumn{2}{c}{\OrbitTableEstimate{3}{-0.02039}{0.00070}{0.00068}}                                                     \\
			$\gamma_{\rm HIRES,pre}$ (km s$^{-1}$)  & \multicolumn{2}{c}{\OrbitTableEstimate{3}{-0.0226}{0.0033}{0.0033}}                                                        \\
			RV slope (m s$^{-1}$ yr$^{-1}$)         & \multicolumn{2}{c}{\OrbitTableEstimate{3}{-2.49}{0.15}{0.15}}                                                              \\
			$\sigma_{\rm APF/Levy}$ (m s$^{-1}$)    & \multicolumn{2}{c}{\OrbitTableEstimate{3}{3.68}{0.28}{0.29}}                                                               \\
			$\sigma_{\rm HIRES,post}$ (m s$^{-1}$)  & \multicolumn{2}{c}{\OrbitTableEstimate{3}{3.26}{0.30}{0.35}}                                                               \\
			$\sigma_{\rm HIRES,pre}$ (m s$^{-1}$)   & \multicolumn{2}{c}{\OrbitTableEstimate{3}{3.25}{0.49}{0.58}}                                                               \\
			$\nu_{\rm Gaia}$                        & \multicolumn{2}{c}{\OrbitTableEstimate{3}{6.4}{1.1}{1.5}}                                                                  \\
			$f_{\rm Gaia}$                          & \multicolumn{2}{c}{\OrbitTableEstimate{3}{0.972}{0.037}{0.039}}                                                            \\
			$\nu_{\rm Hipparcos}$                   & \multicolumn{2}{c}{\OrbitTableEstimate{3}{26}{16}{39}}                                                                     \\
			$f_{\rm Hipparcos}$                     & \multicolumn{2}{c}{\OrbitTableEstimate{3}{0.945}{0.081}{0.083}}                                                            \\
			\hline
		\end{tabular}
		\par\noindent\textit{Notes.} The table including all the systems will be available at the CDS
upon journal publication. Reported values are posterior medians with errors based on the 16th and 84th percentiles. $\sigma$ denotes RV jitter, $\nu$ the Student-$t$ degrees of freedom, and $f$ the astrometric uncertainty scale.
		\endgroup
	\end{table}

\end{appendix}

\end{document}